\documentclass[10pt,twocolumn]{article}
\usepackage[T1]{fontenc}
\usepackage{lmodern}
\usepackage[margin=0.75in]{geometry}
\usepackage{booktabs,amsmath,graphicx,url}
\usepackage[hidelinks]{hyperref}
\title{Wren: A 22k-Parameter Intelligibility Gate for Always-On Wearable Audio on a Microcontroller}
\author{Jian Tian\\Nanjing Embodied Era Technology Co., Ltd.\\\texttt{jimmy@create-z.com}}
\date{}

\begin{document}
\maketitle

\begin{abstract}
Always-on audio devices that feed an AI memory capture mostly silence, noise, music and speech that no recogniser can transcribe. The usual on-device filter is a voice activity detector (VAD), which asks whether someone is speaking. We ask instead whether the speech is clear enough to be worth keeping, and answer with Wren, a five-class depthwise-separable CNN with 22{,}149 parameters (44.5\,KB as int8), trained on synthetic mixtures that are labelled automatically with a reference-based intelligibility score. The metric is the share of audio that must be kept, with a fixed $\pm5$\,s context window, to retain a given share of the characters that a strong recogniser transcribes confidently. On 63.3 hours of continuous recordings from a watch-form-factor ESP32-S3 device lying on a desk, Wren keeps 17.0\% of the audio to retain 95\% of those characters and Silero VAD, which has 11 times as many learned parameters, keeps 17.6\%; the difference is within sampling uncertainty. Without the window Silero needs less audio (14.4\% against 16.6\% at the same target) unless the Wren score is averaged over three seconds (14.4\%). In 3.1 hours on one wearer's wrist both need far more (37.2\% and 43.5\%), and the data are too few to rank them. On the AISHELL-4 far-field meeting test set Wren is worse than Silero. On the device, Wren takes about 0.16\,s per second of audio over 90.8 logged hours, and its logged scores reproduce the offline keep fractions to within 0.3 points. Recording with the radio off lengthens the battery runtime of the watch by a factor of 1.6 to 1.7, which bounds what a gate can save on this hardware by suppressing transmission; in one quiet 93-minute run that uploaded only what Wren kept, the radio was on for 1.2\% of the time and the runtime came close to that bound.
\end{abstract}

\section{Introduction}
Devices that record continuously and pass the audio to a speech recogniser and a language model are becoming a product category. Most of what such a device hears is not worth transmitting, storing or transcribing. In our recordings, an oracle that keeps exactly the seconds containing confidently transcribed characters, plus five seconds of context on either side, would keep between 2\% and 19\% of the audio depending on the session.

The standard filter is a VAD. A VAD is built to detect speech whether or not it is usable: a television in the next room, a distant conversation, speech buried in noise. Recognisers hallucinate on such audio, so keeping it costs bandwidth and backend compute and also pollutes the memory. Detectors of the \emph{wearer's own} speech~\cite{liang2022,voxcare} discard the other side of a conversation, a meeting heard from across a table, or a voice message played on a phone, all of which a memory application needs to keep.

We therefore define the on-device decision as \emph{clarity}: keep a second of audio if it contains speech that is intelligible, regardless of who is speaking, how far away they are, or whether the voice is live or played back. Whether the content is useful is left to the backend.

The pre-transcription gate as a system stage has been proposed before~\cite{sas}, and reference-free intelligibility prediction is an established task~\cite{stoinet}. We combine the two at microcontroller scale and measure the result on long real recordings. Section~\ref{sec:eval} defines the evaluation: the share of audio that must be kept, with a fixed context window, to retain a target share of confidently transcribed characters. Sections~\ref{sec:method} and~\ref{sec:device} describe Wren, a 22k-parameter gate trained on synthetic mixtures with automatic intelligibility labels, and its deployment as an int8 model on an ESP32-S3, with 90.8 hours of on-device timing and score logs and battery-runtime measurements with the radio on, with it off, and with it switched on only to upload what the gate keeps. Sections~\ref{sec:results} and~\ref{sec:negative} compare it with Silero VAD, WebRTC VAD and an energy gate on 63.3 hours of stationary recordings, on a further 13.3 stationary and 3.1 worn hours recorded after the model was frozen, and on AISHELL-4, and report ablations and three retraining attempts that failed.

The outcome is parity. On the stationary recordings and with the window, Wren and a VAD 11 times its size keep the same share of audio to within sampling uncertainty, and they pass the same share of low-confidence text (Section~\ref{sec:ablation}).

The models, the on-device feature-extraction and inference code, and the training and evaluation scripts are available at \url{https://github.com/Jmy-cz/wren-audio-gate}; the watch's recording and upload firmware is not part of the release.

\section{Related Work}
\textbf{Voice activity detection.} WebRTC VAD~\cite{webrtc} and Silero VAD~\cite{silero} are the common baselines. We compare with Silero v6.3, whose 16\,kHz model has about 244k learned parameters, including an LSTM, and a fixed STFT basis of a further 66k coefficients.

\textbf{Wearer and foreground speech.} Liang et al.~\cite{liang2022} detect the wearer's own speech on a smartwatch (39 participants, 31 hours; the released dataset contains features and embeddings). VoxCare~\cite{voxcare} distils a Whisper-based teacher into a ResNet student to find the wearer's speech in hospital recordings; the sensor is a small smartphone that extracts features on the device, and the detector is applied offline. Both target who is speaking, not whether the speech is usable.

\textbf{Gating before transcription.} SAS~\cite{sas} places a gate between VAD and ASR that decides whether speech is addressed to the device, with a model of about half a million parameters (the paper gives both 435k and 520k) on Cortex-A-class hardware. Its reported 90\% reduction in downstream calls is an illustrative calculation from an assumed base rate, and the paper reports classification metrics, not recognition accuracy after gating. Memoro~2~\cite{memoro2} runs a VAD on a phone so that only clips with detected speech are uploaded, and has a large language model assign a significance score to each transcribed chunk.

\textbf{Reference-free intelligibility and error-rate estimation.} STOI-Net~\cite{stoinet} predicts STOI without a clean reference using a CNN-BLSTM with attention. e-WER2~\cite{ewer2} estimates word error rate per utterance without access to the recogniser, from the output of a phoneme recogniser and MFCCs. These models target utterance-level quality estimates and were not designed for a microcontroller. Wren can be read as a very small member of this family with a coarse, per-second output; its size and architecture follow keyword-spotting models for microcontrollers~\cite{dscnn}.

\section{Task and Evaluation}\label{sec:eval}
\textbf{Decision.} Every second, the device classifies the last second of 16\,kHz audio as silence, noise, music, unclear speech or clear speech. Wren's score is the softmax probability of the clear-speech class, and the deployed rule keeps a second when the score is at least 0.5. When a second is kept, the five seconds before and after it are kept as well, so that the backend receives whole exchanges. We refer to this as the $\pm5$\,s window. It is part of the system and is applied to every detector we compare; Section~\ref{sec:ablation} varies it.

\textbf{Reference labels.} We transcribe all recordings with the Whisper~\cite{whisper} large-v3-turbo model, run with faster-whisper~\cite{fw} (int8, beam size 5, language set to Chinese, a one-sentence Mandarin prompt, no conditioning on previous text, word timestamps) and with its built-in VAD disabled, so that the labels do not depend on any detector under test. A segment is \emph{good} if its average log-probability is at least $-0.45$, its compression ratio is at most 2.4, it contains none of a fixed list of known hallucination phrases, and its text, if four characters or longer, does not occur four or more times in the session. A segment is \emph{bad} if its log-probability is at most $-0.7$ or it fails one of the other tests; the remaining segments count as neither. Characters are assigned to seconds by word midpoints. We call the characters of good segments good characters and those of bad segments bad characters.

\textbf{Metric.} For a detector score and a retention target $R$, we report the smallest fraction of audio kept, after the $\pm5$\,s window, at which at least $R$ of the good characters fall in kept seconds. Lower is better. The threshold is swept over every distinct score value, and a pool of sessions shares one threshold. For scale we also report a label oracle: the share of audio taken up by the seconds that contain good characters, plus the window. It corresponds to 100\% retention.

These labels are a proxy. They measure what one recogniser transcribes confidently, not what a person would judge clear. The thresholds were set by hand while inspecting transcripts of session S1 (Section~\ref{sec:data}) and have not been validated against human judgement; Section~\ref{sec:ablation} varies the log-probability threshold. The labels are used for evaluation and not to train the deployed model; one discarded variant in Section~\ref{sec:negative} did train on them.

\section{Method}\label{sec:method}
\textbf{Model.} Wren is a DS-CNN~\cite{dscnn} with width 64 and four depthwise-separable blocks: 22{,}725 parameters during training, 22{,}149 after folding batch normalisation, about 10.6\,M multiply-accumulates per inference. The input is a $49\times40$ log-mel patch (512-sample frames, 320-sample hop, 40 mel bands from 50 to 8000\,Hz, natural log), normalised with a fixed global mean and standard deviation. There is no per-clip level normalisation.

\textbf{Training data.} All training clips are synthetic mixtures. Speech comes from 400 AISHELL-1 speakers~\cite{aishell1}; noise and music from MUSAN~\cite{musan} and the CC0 and CC~BY clips of FSD50K~\cite{fsd50k}; room impulse responses are the simulated ones of OpenSLR SLR28~\cite{rirs}; wind noise is synthesised with the generator of Mirabilii et al.~\cite{windgen}. To match the device, the mixtures also use a self-noise spectrum measured on the target hardware and 40 minutes of speech-free background (room tone and non-speech events) recorded with the device during the first four hours of the session that S2 is taken from (Section~\ref{sec:data}). Those hours are excluded from all tests. Speakers, uploaders and background clips are disjoint across train, validation and test. Each class has 8{,}000 training, 1{,}000 validation and 1{,}000 test clips of one second.

\textbf{Intelligibility labels.} A speech clip is rendered in one of five styles (close talker, nearby talker, meeting, media playback, far talker) or as babble, with random level, direct-to-reverberant ratio, room, background and signal-to-noise ratio. We compute ESTOI~\cite{estoi} between a three-second mixture and its clean source and cut the one-second window with the most speech. Mixtures with ESTOI $\ge0.45$ are labelled clear, those $\le0.33$ unclear, and those in between are rejected and resampled. The two thresholds bracket the transition seen in a calibration on 320 utterances: Whisper's median character error rate is 0.94 or more for ESTOI below 0.3, 0.35 between 0.3 and 0.4, 0.23 between 0.4 and 0.5, and 0.12 or less above 0.5.

\textbf{Training.} AdamW, peak learning rate $3\times10^{-3}$ with a one-cycle schedule, 30 epochs, label smoothing 0.05. On the synthetic test set the model reaches 80.7\% five-class accuracy as a float model and 81.0\% as the deployed int8 model, with 93.9\% recall on clear speech in both.

\section{Data}\label{sec:data}
\textbf{Device.} A watch-form-factor board with an ESP32-S3, two MEMS microphones and an ES7210 ADC, recording 16\,kHz stereo and either streaming it over Wi-Fi to a local machine or storing it on an SD card for later upload. All models use the left channel.

\textbf{Stationary recordings.} Three continuous sessions recorded in the author's home and office on consecutive days: S1 14.76\,h, S2 11.25\,h and S3 37.25\,h, in total 63.26\,h and 58{,}652 good characters. S2 is a 15.3-hour session without its first 4.1 hours, which supplied the background clips used in training. \textbf{The device was lying on a desk on USB power, so these are stationary ambient recordings, not on-body recordings.} S2 and S3 carry an accelerometer log: the device was on USB power for more than 99.9\% of the time and registered motion in 0.13\% of the 10-second windows. S1 predates the motion log; its battery log shows the device charging and then full for the whole session. They contain face-to-face conversation, phone calls, media playback, keyboard and room noise, and long quiet periods. Speech is Mandarin. S1--S3 are also our development data: the variants in Section~\ref{sec:negative} were compared on them, and the window and the label thresholds were chosen with them in view.

\textbf{Worn recordings.} Three evening segments with the watch on the author's wrist and running from its battery, recorded in the same home and office as the stationary sessions: 57, 19 and 110 minutes, in total 3.10\,h and 5{,}816 good characters. The first two were streamed over Wi-Fi like the stationary sessions; the third was stored on the SD card with the radio off (Section~\ref{sec:device}). The accelerometer registers motion in 66\%, 92\% and 80\% of the 10-second windows of the three segments.

\textbf{A later stationary stretch (S4).} The session that contains the third worn segment also contains 13.34\,h with the watch on a charger, in the evening and overnight (3{,}834 good characters). S4 and the worn segments were recorded after the model, the window and the label rule had been frozen, and we treat them as held out.

\textbf{Speakers.} We clustered ECAPA~\cite{ecapa} embeddings of 5{,}050 good segments from S1, S3 and the first 9.6 hours of the S2 session. The clustering does not give a reliable speaker count, because the segments have a median length of 1.8\,s. At the two coarsest settings the largest cluster, which is about 8--17\,dB louder than the others and presumably the device owner, holds 17\% and 19\% of the good characters, so most of the speech worth keeping comes from other talkers, including played-back voices.

\textbf{Public data.} The AISHELL-4 test set~\cite{aishell4} (12.7\,h, 20 meetings, first channel), with its manual transcripts as labels. It is used for testing only.

\textbf{Privacy.} The recordings contain private conversations. Audio and transcripts stay on a local machine, all analysis scripts print statistics only, and no cloud service is used. The household members and colleagues who appear in the recordings gave written permission for research use; voices in played-back media and remote parties of calls were captured incidentally. The audio, the transcripts and the per-second scores and labels derived from them are not released.

\section{Results}\label{sec:results}
\begin{figure*}[t]\centering
\includegraphics[width=\textwidth]{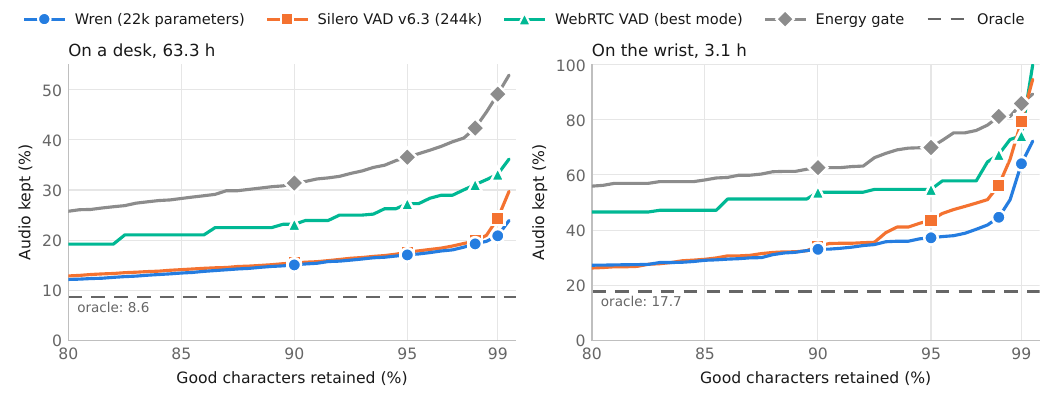}
\caption{Audio that must be kept, with the $\pm5$\,s window, to retain a given share of good characters. Left: the stationary pool S1--S3. Right: the worn segments; note the different vertical scale. Markers are at 90, 95, 98 and 99\%. The dashed line is the label oracle (the seconds with good characters plus the window, 100\% retention).}\label{fig:tradeoff}
\end{figure*}

\begin{table*}[t]\centering\small
\caption{Audio kept (\%), with the $\pm5$\,s window, to retain 90\,/\,95\,/\,98\% of good characters. Lower is better. The pool is S1--S3 with one shared threshold. S4 and the worn segments were recorded after the model, the window and the label rule were frozen. Oracle: the seconds with good characters plus the window, which is 100\% retention. WebRTC VAD: best of its four modes in each cell.}\label{tab:main}
\setlength{\tabcolsep}{3.5pt}
\begin{tabular}{lcccccc}\toprule
 & Pool S1--S3 & S1 & S2 & S3 & S4, held out & Wrist, held out \\
 & 63.26\,h & 14.76\,h & 11.25\,h & 37.25\,h & 13.34\,h & 3.10\,h \\\midrule
Oracle & 8.6 & 7.8 & 19.3 & 5.8 & 2.4 & 17.7 \\
Energy gate & 31.4\,/\,36.5\,/\,42.4 & 28.4\,/\,30.8\,/\,35.6 & 47.9\,/\,53.8\,/\,57.7 & 27.5\,/\,34.8\,/\,43.4 & 21.5\,/\,31.9\,/\,33.7 & 62.7\,/\,70.0\,/\,81.3 \\
WebRTC VAD & 23.1\,/\,27.3\,/\,31.1 & 21.3\,/\,25.9\,/\,27.9 & 37.6\,/\,41.6\,/\,46.0 & 19.5\,/\,24.5\,/\,28.7 & 10.3\,/\,12.6\,/\,14.2 & 53.7\,/\,54.8\,/\,67.5 \\
Silero VAD & 15.4\,/\,17.6\,/\,19.8 & 9.8\,/\,11.1\,/\,12.3 & 29.1\,/\,32.1\,/\,34.0 & 13.7\,/\,16.2\,/\,18.1 & 6.9\,/\,7.6\,/\,9.1 & 34.2\,/\,43.5\,/\,56.3 \\
Wren & 15.0\,/\,17.0\,/\,19.2 & 9.9\,/\,12.1\,/\,14.7 & 28.9\,/\,31.1\,/\,33.5 & 13.1\,/\,14.8\,/\,17.3 & 6.0\,/\,7.2\,/\,8.6 & 33.0\,/\,37.2\,/\,44.6 \\\bottomrule
\end{tabular}\end{table*}

\subsection{Stationary recordings}
Table~\ref{tab:main} gives the keep fractions for the pool, for each session and for the held-out data, and Figure~\ref{fig:tradeoff} the whole trade-off curve for the pool and for the worn segments. Silero is scored by the mean of its frame probabilities in each second. Its own hysteresis and padding are not used; the window plays that role for every detector. WebRTC VAD is scored by the fraction of 30\,ms frames it marks as speech in each second. The energy gate scores a second by its level above a causal noise floor, the 5th percentile of the previous 20 minutes.

Pooled over S1--S3, Wren needs 15.0\,/\,17.0\,/\,19.2\% of the audio and Silero 15.4\,/\,17.6\,/\,19.8\%. A bootstrap over 30-minute blocks (125 blocks, 2{,}000 resamples) gives 95\% intervals for the difference Silero minus Wren of $-0.5$ to $+1.3$ points at 90\%, $-0.7$ to $+1.6$ at 95\% and $-0.8$ to $+5.1$ at 98\%, so the two detectors cannot be separated on this pool. Wren is ahead on S2 and S3 by 0.2 to 1.4 points and behind on S1 by 0.2 to 2.3. The two classical baselines are far behind on every session: at 95\% on the pool the energy gate needs 36.5\% and WebRTC VAD 27.3\%. WebRTC's most aggressive mode cannot reach 90\% retention short of keeping everything, because the seconds in which it marks any frame hold, with the window, only 83.9\% of the good characters.

\textbf{The excluded hours.} On the first 4.1 hours of the S2 session, which are excluded because the training backgrounds were cut from them, Wren needs 24.9\% at 95\% and Silero 35.7\%. On the rest of that session the gap is one point. We cannot tell how much of the eleven points is leakage and how much is the content of that morning.

\textbf{Where Wren loses.} On S1, with both models at a threshold of 0.5 and the window, 92.6\% of good characters fall in seconds kept by both, 5.5\% in seconds kept only by Silero and 0.2\% only by Wren. The seconds with good characters that only Silero keeps are quiet (median level $-49.3$\,dBFS, against $-42.5$ for those Wren keeps); Wren classifies 63\% of them as unclear speech and 28\% as music. Split by speaker cluster and scored per second without the window, Wren and Silero both keep 80.9\% of the loudest talker's good seconds, but Wren keeps 38.1\% of the other talkers' against 56.8\% for Silero. Wren is stricter on quiet, distant speech that the recogniser can still transcribe; the context window recovers most of it.

\textbf{Seconds without text.} On the 192{,}081 pool seconds in which the recogniser transcribed nothing, Silero at 0.5 fires on 1.47\% and Wren on 0.73\%, before the window. At 0.5 Wren also retains fewer good characters (Section~\ref{sec:device}), so the lower figure reflects a stricter operating point.

\textbf{Held-out stationary data.} On S4 (oracle 2.4\%) the order is the same as on the pool, 6.0\,/\,7.2\,/\,8.6\% for Wren against 6.9\,/\,7.6\,/\,9.1\% for Silero, and the bootstrap intervals again include zero ($-1.2$ to $+5.3$ points at 95\%, 26 blocks).

\subsection{On the wrist}
The right panel of Figure~\ref{fig:tradeoff} and the last column of Table~\ref{tab:main} pool the three worn segments. The oracle figure (17.7\%) is close to that of S2 (19.3\%), yet at 95\% Wren needs 37.2\% against 31.1\% on S2 and Silero 43.5\% against 32.1\%: at a similar density of usable speech, on-body audio is harder for both. The classical baselines keep more than half of the audio.

Wren and Silero are about a point apart at 90\% and Wren needs less at 95\% and 98\%. The sample is small, so we checked how far this can be trusted. A bootstrap over five-minute blocks (35 blocks, 2{,}000 resamples) gives 95\% intervals for Silero minus Wren of $-3.4$ to $+9.8$ points at 90\% (observed $+1.2$), $-1.8$ to $+15.1$ at 95\% ($+6.4$) and $+1.4$ to $+23.4$ at 98\% ($+11.6$). Per segment, Wren needs less than Silero at 95\% and 98\% in all three, and more at 90\% in two of them (43.0\% against 31.6\% on the 19-minute segment, 28.4\% against 27.7\% on the longest). With a stricter label threshold the order at 90\% and 95\% reverses (Section~\ref{sec:ablation}). Three hours are not enough to rank the two.

At the deployed threshold of 0.5 Wren keeps 31.9\% of the worn audio and retains 89.0\% of good characters; Silero at 0.5 keeps 31.4\% and retains 87.4\%. On the 8{,}307 worn seconds in which the recogniser transcribed nothing, Wren fires on 2.7\% and Silero on 4.1\%.

\subsection{AISHELL-4}
In this corpus 92.2\% of seconds contain speech, so the keep-fraction metric is uninformative and we report discrimination between seconds with and without speech (Table~\ref{tab:aishell}). Wren is close to Silero in AUC but, at a threshold of 0.5, keeps only 60.6\% of the transcribed characters against 82.5\%. The loss is in the larger rooms: Wren keeps 84\% of characters in the small rooms, 37\% in the medium and 49\% in the large ones, against 88\%, 74\% and 81\% for Silero.

\begin{table}[t]\centering\small
\caption{AISHELL-4 test (12.7\,h). Characters kept and non-speech seconds kept (\%) at threshold 0.5, no window. WebRTC VAD was run in modes 2 and 3; a dash means not computed.}\label{tab:aishell}
\setlength{\tabcolsep}{4pt}
\begin{tabular}{lrrr}\toprule
 & AUC & chars kept & non-sp.\ kept \\\midrule
Energy gate & 0.786 & -- & -- \\
WebRTC VAD & 0.854--0.873 & -- & -- \\
Silero VAD & 0.969 & 82.5 & 4.0 \\
Wren & 0.949 & 60.6 & 1.8 \\\bottomrule
\end{tabular}\end{table}

\subsection{Ablation and sensitivity}\label{sec:ablation}
\textbf{Clear speech against any speech.} Wren also has an unclear-speech class, so the sum of its two speech classes is a speech-presence score from the same network. Gating on that score needs 20.9\% of the stationary audio at 95\% instead of 17.0\%, and 46.2\% on the wrist instead of 37.2\% (Table~\ref{tab:ablation}). This compares two read-outs of one network; we did not train a speech-presence model of the same size.

\begin{table}[t]\centering\small
\caption{Audio kept and bad characters passed (\%) at 95\% retention of good characters, with the window.}\label{tab:ablation}
\setlength{\tabcolsep}{5pt}
\begin{tabular}{lrrrr}\toprule
 & \multicolumn{2}{c}{Pool S1--S3} & \multicolumn{2}{c}{Wrist} \\
 & kept & bad & kept & bad \\\midrule
Silero VAD & 17.6 & 17.3 & 43.5 & 67.2 \\
Wren, clear speech & 17.0 & 17.1 & 37.2 & 59.6 \\
Wren, any speech & 20.9 & 24.4 & 46.2 & 69.8 \\\bottomrule
\end{tabular}\end{table}

\textbf{Low-confidence text.} The motivation for gating on clarity is that a recogniser produces unreliable text on unclear audio; without a VAD, Whisper emits more bad characters than good ones on the stationary pool (83{,}185 against 58{,}652). At 95\% retention of good characters, however, Wren passes 17.1\% of the bad characters and Silero 17.3\%. On the desk, a VAD score thresholded high filters low-confidence text as well as the clarity score does, and either removes more than four fifths of it. On the wrist Wren passes 59.6\% and Silero 67.2\%, and neither removes even half.

\textbf{Context window.} The comparison depends on the window (Table~\ref{tab:window}). Without it Silero is ahead on the pool at every target, and its 14.4\% at 95\% is lower than anything Wren reaches at that target with any window. From $\pm1$\,s upwards the two are within 1.3 points of each other and Wren needs the same or slightly less. The held-out data behave the same way: without the window, at 95\%, Wren needs 41.0\% against 40.3\% on the wrist and 12.0\% against 7.4\% on S4. Wren fires on fewer seconds and relies on the window to recover the quieter speech around them.

\textbf{Score smoothing.} Wren scores each second in isolation, whereas Silero is recurrent. Replacing the Wren score by its centred three-second mean and using no window closes the gap at 95\% and 98\% (last row of Table~\ref{tab:window}): the pool needs 12.2\,/\,14.4\,/\,17.9\%, against 11.4\,/\,14.4\,/\,20.0\% for Silero without the window. At 90\% Silero stays ahead by 0.8 points (bootstrap interval 0.0 to 1.5); at 95\% and 98\% the intervals for Silero minus smoothed Wren include zero ($-1.4$ to $+1.8$ and $-1.4$ to $+6.6$ points). The same mean leaves Silero's own 95\% figure within 0.1 points on the pool, on S4 and on the wrist. On the held-out data the smoothed Wren score without the window needs 6.3\% on S4 and 34.2\% on the wrist at 95\%, against 7.4\% and 40.3\% for Silero without the window; these intervals also include zero ($-0.8$ to $+3.7$ and $-3.2$ to $+12.8$ points). Smoothing with no window also needs less audio than the deployed combination of the raw score and the $\pm5$\,s window on the pool (14.4\% against 17.0\% at 95\%, interval for the difference $+1.6$ to $+3.5$ points); adding the window to the smoothed score brings it back to 16.6\%. The window was chosen to hand the backend complete exchanges, which this metric does not measure, and the firmware used in this study does not smooth. An application that does not need the context can smooth the score, or use the VAD, and keep less.

\begin{table}[t]\centering\small
\caption{Effect of the context window on the pool S1--S3: audio kept (\%) at 90, 95 and 98\% retention. Last row: centred three-second mean of the score, no window.}\label{tab:window}
\setlength{\tabcolsep}{4pt}
\begin{tabular}{lrrrrrr}\toprule
 & \multicolumn{3}{c}{Silero VAD} & \multicolumn{3}{c}{Wren} \\
Window & 90 & 95 & 98 & 90 & 95 & 98 \\\midrule
none & 11.4 & 14.4 & 20.0 & 12.2 & 16.6 & 29.5 \\
$\pm1$\,s & 12.7 & 15.1 & 19.2 & 12.7 & 15.1 & 18.0 \\
$\pm2$\,s & 13.7 & 16.0 & 19.4 & 13.4 & 15.4 & 18.3 \\
$\pm5$\,s & 15.4 & 17.6 & 19.8 & 15.0 & 17.0 & 19.2 \\
$\pm10$\,s & 17.4 & 19.1 & 21.3 & 16.7 & 18.9 & 20.9 \\\midrule
3\,s mean, none & 11.8 & 14.3 & 18.4 & 12.2 & 14.4 & 17.9 \\\bottomrule
\end{tabular}\end{table}

\textbf{Label threshold.} Moving the log-probability threshold for good segments from $-0.45$ to $-0.30$ or $-0.60$ leaves Wren ahead of Silero on the pool at 90, 95 and 98\%, by 0.3 to 1.7 points. The held-out data are less stable. On the wrist the stricter threshold, which leaves 3{,}308 good characters, puts Silero ahead at 90\% and 95\% (25.1\,/\,32.5 against 30.7\,/\,35.9). On S4 the looser threshold puts Silero ahead at 95\% and 98\% (7.7\,/\,9.4 against 10.4\,/\,41.6): the characters it adds are in speech that Wren rejects. Which detector needs less audio therefore depends on what counts as worth keeping.

\textbf{Model size.} We retrained the same recipe at about a quarter and at four times the size (Table~\ref{tab:size}). Accuracy on the synthetic test set rises with size, from 78.9\% to 81.2\%, but the keep fractions on real recordings do not improve: at 95\% the three models need 16.9, 17.0 and 17.1\% on the pool, and at that target the smallest is at least as good as the deployed one on S4 and on the wrist. Capacity is not what limits Wren on this task. The deployed model is larger than it needs to be; the 5.6k-parameter model needs a quarter of the multiply-accumulates and has not yet been run on the device.

\begin{table}[t]\centering\small
\caption{Model size, same training recipe. Parameters after folding batch normalisation; five-class accuracy on the synthetic test set (\%); audio kept (\%) at 95\% retention with the window.}\label{tab:size}
\setlength{\tabcolsep}{3.5pt}
\begin{tabular}{lrrrrrr}\toprule
Width $\times$ blocks & Params & MACs & Acc. & Pool & S4 & Wrist \\\midrule
$32\times3$ & 5{,}605 & 2.6\,M & 78.9 & 16.9 & 6.3 & 36.5 \\
$64\times4$, deployed & 22{,}149 & 10.6\,M & 80.7 & 17.0 & 7.2 & 37.2 \\
$128\times5$ & 94{,}853 & 46.4\,M & 81.2 & 17.1 & 6.8 & 38.7 \\\bottomrule
\end{tabular}\end{table}

\section{On-Device Measurements}\label{sec:device}
Wren runs on the ESP32-S3 with TensorFlow Lite Micro~\cite{tflm} as a fully int8 model (44.5\,KB) with a C front end; the tensor arena is 109\,KB in external RAM. Post-training quantisation was calibrated on 3{,}000 unlabelled feature patches, half from the synthetic training set and half from the S2 session. The offline results in Section~\ref{sec:results} use the float model, and the int8 model is evaluated below on S1 and on sessions recorded after S2. During recording the firmware logs one score per second.

\textbf{Timing and coverage.} Over 90.8\,h of logged operation (326{,}954 seconds, every session uploaded by 20 December, when the analysis was frozen) a score was logged for more than 99.99\% of seconds. While streaming, the processing time per second of audio has a median of 159\,ms, a 95th percentile of 163\,ms and a maximum of 213\,ms; feature extraction accounts for about 22\,ms of it.

\textbf{Agreement.} Fed with offline features, the int8 model and the float model make the same decision at 0.5 on 99.83\% of the seconds of S1; of the seconds on which either fires, both fire on 96.4\%. The scores logged by the device itself on S3 give keep fractions of 13.2\,/\,15.0\,/\,17.1\% at 90\,/\,95\,/\,98\%, against 13.1\,/\,14.8\,/\,17.3\% offline. The device's one-second windows are not aligned with the offline ones. On the 27{,}299 seconds where the two coincide to within 0.1\,s, the decisions agree on 99.3\% (Cohen's $\kappa$ 0.87), and of the seconds on which either fires, both fire on 77\%. Per-second decisions near the threshold therefore differ, but the end-to-end keep fractions are within 0.3 points.

\textbf{Data reduction.} At the deployed threshold of 0.5 with the window, the device marked 10.5\% of the 90.8\,h as kept. For 16-bit stereo at 16\,kHz this is 0.58\,GB per day instead of 5.53\,GB, and about a tenth of the backend transcription load. The firmware that produced these logs still transmitted everything; a later version that uploads only the kept seconds is measured at the end of this section.

\textbf{Retention at the deployed threshold.} A fixed threshold does not give a fixed retention. Offline, on the stationary pool, 0.5 with the window keeps 14.9\% of the audio and retains 89.8\% of the good characters (92.9, 90.5 and 87.2\% on S1--S3); Silero at 0.5 keeps 17.0\% and retains 94.1\%. On the worn segments Wren retains 89.0\%. On S4 it keeps 4.1\% and retains only 62.4\% (Silero: 4.4\% and 65.6\%), although 6.0\% would suffice for 90\% at a lower threshold. A deployment that needs a retention target has to calibrate the threshold on its own audio.

\textbf{Compute.} On one desktop CPU thread Wren takes about 0.26\,ms per second of audio including features and Silero about 1.85\,ms, a ratio of about 7 (6.7 and 7.2 in two runs). Silero has not been run on the microcontroller. We did not measure current. The ESP32-S3 datasheet~\cite{s3ds} lists 18--40\,mA more for one core active at 240\,MHz than for both cores idle (modem-sleep figures for modules without PSRAM); at a 15.9\% duty cycle and 3.3\,V this is an average of 3--6\,mA, or about 9--21\,mJ per second of audio.

\textbf{Store-and-forward and battery runtime.} To find out what the radio costs, we added a mode in which the firmware writes audio and logs to the SD card with Wi-Fi switched off and uploads the session when the watch is next on a charger. A 15.2-hour session recorded this way lost no audio frames; one score was logged for each of 54{,}673 consecutive seconds with a median processing time of 152.8\,ms (95th percentile 153.8\,ms, maximum 178\,ms), slightly faster than while streaming; and the upload ran at 5.6 times real time. Worn and starting from a full charge, the watch went from 99\% to 8\% on its fuel gauge in 110 minutes in this mode. In two battery runs that streamed over Wi-Fi, the drop from 99\% to 7--8\% took 69 and 65 minutes. Switching the radio off and writing to the card instead therefore lengthened runtime by a factor of 1.6 to 1.7, which puts streaming at roughly 40\% of the average draw. This bounds what any gate can save on this board by suppressing transmission: the other 60\% goes to the processor, which stays awake to capture audio, the microphones and ADC, storage and the display. These are single runs read from the fuel gauge of the power-management chip, with display wake-ups and time on the wrist not controlled.

\textbf{Selective upload.} After these measurements we changed the firmware so that the gate controls the radio. Audio is still written to the SD card in five-minute files with Wi-Fi off. When a file closes, the firmware takes the seconds that Wren scored at 0.5 or above, adds five seconds on either side, and, if there are any, switches Wi-Fi on, sends them and switches it off again; a file with none leaves the radio off. The full recording stays on the card and is uploaded on the charger as before, which lets us check what was sent. In one 93-minute run on the wrist and on battery, Wren fired on 133 seconds and the window widened these to 5.5\% of the run, most of it in the first quarter of an hour. Of the 18 files completed before the run was stopped, 7 led to an upload and 11 did not; no upload failed. The radio was on for 65.6\,s in total, 1.2\% of the run, of which about 1.2\,s each time went to joining the network. The 301 seconds sent, 5.6\% of those 90 minutes, were the seconds the log said should be sent and matched the full recording byte for byte. The fuel gauge fell from 96\% to 12\% in 92 minutes. Over the same interval of the gauge the radio-off run above took 96 minutes and the two streaming runs 63 and 60. A control run on the same five-minute schedule that uploaded every file in full had the radio on for 18.9\% of its 89 minutes and took 78 minutes over that interval. Uploading in batches therefore recovers about half of the runtime that streaming costs, and sending only what the gate keeps recovered nearly all of it on this quiet session: the 4-minute gap to the radio-off run is about the size of the gap between the two streaming runs. The control run is also the worst case for the gate, since uploads ran at about five times real time and a session in which everything is kept has the radio on for a fifth of the time. How much the gate saves depends on the session: on the control run Wren's scores with the window would have kept 74.3\% of the audio, against 5.5\% on the gated run.

\section{What Did Not Help}\label{sec:negative}
The three variants below keep the architecture and change the training data. None was deployed. All were judged on S1 and S2.
\begin{itemize}
\item \textbf{More quiet clear speech.} Raising the share of clear clips below $-45$\,dBFS from 19\% to 41\% changed the 95\% keep fraction on S1 only from 12.1\% to 11.8\%, made it worse on S2 (31.7\% from 31.1\%) and without the window (14.8\% from 13.0\% on S1), and lowered retention at the deployed threshold (91.6\% from 92.9\% on S1). Our diagnosis that the synthetic level prior caused the misses on quiet speech was wrong.
\item \textbf{Intelligibility against the reverberant reference.} Computing ESTOI against reverberant instead of dry speech improved AISHELL-4 (characters kept 74.5\%, AUC 0.956) but on our recordings it only made the model more permissive: the 95\% keep fraction was 12.2\% against 12.1\% on S1 and 32.8\% against 31.1\% on S2.
\item \textbf{Adding pseudo-labelled real audio.} Adding seconds of the S2 session, labelled by the recogniser, shifted the model toward keeping more. On S1, at 0.5 with the window, it keeps 17.0\% of the audio against 11.4\%, and at 95\% retention it needs 13.1\% against 12.1\%.
\end{itemize}
We suspect that changes to the synthetic data have stopped paying off and that further gains on quiet and far-field speech need real far-field training data. The one attempt above to add real data used a single session and recogniser labels, and does not settle the question.

\section{Limitations}
The evidence comes from one device, one wearer, one home and one office over one week, in Mandarin. The pool and S4, 76.6 hours together, were recorded with the device on a desk or charger, and only 3.1 hours on the wrist, in the evening; outdoor and transit scenes are absent. S1--S3 were used during development, and the training backgrounds were recorded with the same device in one of the same rooms, so only S4 and the worn segments are held out.

The reference labels are one recogniser's confidence and have not been checked against human judgement. Section~\ref{sec:ablation} shows that the label threshold, like the window, can change which detector needs less audio.

The energy case is incomplete. Battery figures are single runs read from a fuel gauge, current was not measured, and selective upload and its control were each run on battery once, the former on a quiet session. Silero was run on a desktop CPU without its own post-processing and was not ported to the microcontroller.

\section{Conclusion}
A 22k-parameter network that scores clarity can stand in for a VAD 11 times its size as the gate in front of a recogniser. On our stationary recordings and with a context window, the two keep the same share of audio, to within sampling uncertainty, for the same share of usable text; without the window Wren needs its score averaged over three seconds to stay level at 95\% and 98\% retention. Capacity is not what holds Wren back: a model with a quarter of its parameters does as well, and one four times larger does no better. A fixed threshold does not give a fixed retention. At 0.5 Wren retains about 90\% of the good characters on the stationary pool and on the wrist but only 62\% on a quiet night, so the threshold has to be calibrated on the audio it will see. On this watch streaming accounts for about 40\% of the average power draw. Uploading only what Wren kept recovered nearly all of that on one quiet 93-minute run, but the rest is drawn by the processor, microphones and storage, so gating transmission cannot by itself deliver long battery life. Wren's weak point is quiet and far-field speech, which our changes to the synthetic training data did not fix. Still to be measured are the saving on sessions with more speech, and whether the parity holds on the body and for other wearers.

\section*{Use of AI Tools}
Generative AI tools were used to assist with analysis scripts, firmware and the drafting of this manuscript. The author checked the results and the text and takes full responsibility for them.

\end{document}